\documentclass[trackchanges,twocolumn]{aastex701}
\usepackage{bm}
\usepackage{mathcomp}
\usepackage{comment}

\newcommand{\DM}{{\rm DM}}

\begin{document}
\title{Measuring the Hubble Constant with FRB--Galaxy Angular Cross-Correlations \\
and Application to the Second CHIME/FRB Catalog}
\author[orcid=0000-0001-6010-714X]{Tomoki Wada}
\affiliation{Frontier Research Institute for Interdisciplinary Sciences, Tohoku University, Sendai, Japan}
\affiliation{Astronomical Institute, Graduate School of Science, Tohoku University, Sendai, Japan}
\affiliation{Department of Physics, National Chung Hsing University, 145 Xingda Rd., South Dist., Taichung 40227, Taiwan}
\affiliation{The Hong Kong Institute for Astronomy and Astrophysics, The University of Hong Kong, Pokfulam Road, Hong Kong, China}
\affiliation{Department of Physics, The University of Hong Kong, Pokfulam Road, Hong Kong, China}
\email[show]{tomoki.wada@astr.tohoku.ac.jp}  
\author[orcid=0000-0001-7228-1428]{Tetsuya Hashimoto} 
\affiliation{Department of Physics, National Chung Hsing University, 145 Xingda Rd., South Dist., Taichung 40227, Taiwan}
\email{}
\author[orcid=0000-0002-1688-8708]{Shotaro Yamasaki}
\affiliation{Department of Physics, National Chung Hsing University, 145 Xingda Rd., South Dist., Taichung 40227, Taiwan}
\email{}
\author[orcid=0000-0002-6821-8669]{Tomotsugu Goto}
\affiliation{Department of Physics, National Tsing Hua University, 101, Section 2. Kuang-Fu Road, Hsinchu, 30013, Taiwan}
\affiliation{Institute of Astronomy, National Tsing Hua University, 101, Section 2. Kuang-Fu Road, Hsinchu, 30013, Taiwan}
\email{}
\begin{abstract}
The Hubble constant ($H_0$) remains one of the most fundamental yet debated parameters in modern cosmology. While fast radio bursts (FRBs) have emerged as powerful probes for cosmology, their utility has been limited by the small sample with identified host galaxies.
In this Letter, we present a novel method to estimate $H_0$ 
using FRBs without identified host galaxies. These FRBs are more numerous than those with identified hosts.
By evaluating the positional angular cross-correlation between dispersion measure ($\DM$)-binned FRBs and redshift-binned galaxies, we reconstruct the probability distributions of $\DM$ for different redshifts, from which $H_0$ can be extracted.
Applying this method to FRBs from the Second CHIME/FRB Catalog and galaxies from the DESI Legacy Imaging Survey, we obtain $H_0=76.7_{-16.2}^{+25.0}\,{\rm km\,s^{-1}\,Mpc^{-1}}$ at the $1\sigma$ confidence level with a $p$-value of $0.014\pm0.004$.
Furthermore, we demonstrate that future samples with 10--30 times more FRBs than the current 
catalog can achieve a precision of approximately 10\%, establishing this cross-correlation technique as a powerful, localization-free tool for precision cosmology in the FRB era.
\end{abstract}
\keywords{\uat{Fast radio bursts}{2008} ---
          \uat{Hubble constant}{758} ---
          \uat{Large-scale structure of the universe}{902}}
\section{Introduction} 

\setcounter{footnote}{0}

%Hubble 
The Hubble constant, $H_0$, which characterizes the expansion rate of
the Universe, is one of the most fundamental yet debated 
parameters in modern physics.
The discrepancy between the Hubble constant values estimated from 
the cosmic microwave background (CMB) within the $\mathrm{\Lambda CDM}$ 
model ($67.66\pm0.42\,\mathrm{km\,s^{-1}\,Mpc^{-1}}$; \citealp{PlanckVI2020})
and that derived from the local distance ladder using Type Ia supernovae (SNIa)
($73.18\pm0.88\,\mathrm{ km\,s^{-1}\,Mpc^{-1}}$; 
\citealp{RieAda2025,RieYua2022}) 
is known as the ``Hubble tension'' and represents a significant challenge
in modern cosmology \citep{PlanckVI2020,RieYua2022,DiVMen2021}. 
Recently, the multi-messenger observation of 
the binary neutron star merger GW170817
has enabled the independent determination of the Hubble constant, implying 
$70.0^{+12.0}_{-8.0}\,\mathrm{km\,s^{-1}\,Mpc^{-1}}$ 
(\citealp{LIGO2017gw,LIGO2017Hubble};
see also \citealp{HotNak2019}), 
but the precision remains insufficient to resolve the Hubble tension
owing to the statistical limitation.
Therefore, further independent measurements of $H_0$ are essential to 
resolve this tension (e.g.,
\citealp{Sch1986,KyuSet2017,SoaPal2019} 
for dark sirens;
\citealp{Ref1964,CollMon2019,WonSuy2020,CaoZhe2022,XioSon2026}
for strong lensing; 
\citealp{AlaAub2021}
for baryon acoustic oscillations).

%FRB
Fast radio bursts (FRBs) are millisecond-duration, bright
radio transients originating at cosmological distances
\citep{Lor2007,Tho2013}. 
The combination of their short duration and extragalactic
origin enables the measurement of dispersion measures (DMs)
across cosmological distances.
Although the details of FRBs remain under debate
(see 
\citealp{Kat2018,PlaWel2019,CorCha2019_FRB,Zha2020_mechanism,Lyu2021_emission,PetHes2021_FRB,Zha2023_FRB_physics}
for reviews),
FRBs serve as powerful probes for cosmology 
\citep[e.g.,][]{Iok2003,Ino2004,MunJul2018,Mac2020,Tak2024,DaiXia2021,BapPro2024,ZhaZha2025}.
Of particular interest is the spatial cross-correlation (CC)
between FRB properties (source sky position or DM distribution) and large-scale 
structures, such as galaxies, dark matter halos, 
or the thermal Sunyaev–Zeldovich effect
\citep{ShiKas2017,RafSmi2021,TakIok2021,ZhuZha2022,ShiTak2022,SagAlo2024,WanMas2025,TakIok2025,PenYu2025,ShiTak2026,ShaKra2026,ShaKra2026_2,RaiWan2026,SabFer2026}.

%previous works
FRBs have been increasingly utilized to measure the Hubble constant
independently of the CMB and the SNIa. For FRBs with identified host galaxies,
the combination of their spectroscopic redshifts and 
DMs provide ways to determine $H_0$
\citep[e.g.,][]{Mac2020,WuZha2022,JamGho2022,ZhuZha2022,HagRei2022,YanHas2025,XuFen2025,KalUni2026,ZhuKal2026,SalFar2026,ZhaLi2026}. 
However, the number of FRBs with identified 
host galaxies is currently limited to approximately 100
\citep[e.g.,][]{GaoWu2025,KalUni2026},
significantly smaller than the total population of about 
3600 \citep{CHIME2nd2026}.
This small sample size limits the statistical precisions
of the resulting $H_0$ estimates. Although alternative methods 
utilizing unlocalized FRBs have been proposed 
\citep{ZhaZha2022,GaoWu2025,LiuWei2026},
some of these rely on the intrinsic statistical properties of FRBs,
such as their energy distribution.
Consequently, new methods that utilize large unlocalized 
samples with less reliance on such statistical assumptions 
are indispensable for future cosmological applications.

%this paper
In this Letter, we propose a  method to measure
the Hubble constant by using the positional 
CC between DM-binned FRBs and redshift-binned galaxies.
Previous applications of FRB CCs include 
FRB–galaxy associations with the First CHIME/FRB Catalog \citep{RafSmi2021}, 
CCs between FRB DMs and foreground galaxies with the Second CHIME/FRB Catalog \citep{WanMas2025}, and 
FRB–galaxy CCs using DM-binned FRBs and redshift-binned galaxies to constrain the FRB redshift distribution and baryon clustering with mock data \citep{RaiWan2026}. 
In contrast, our method uses the FRB–galaxy CC across DM and redshift bins to constrain the DM–redshift relation and $H_0$.
In Section~\ref{sec:method}, we briefly describe 
the theoretical background and detail the data and 
statistical method employed in our analysis.
In Section~\ref{sec:result}, we present the Hubble constant 
derived from the second CHIME/FRB catalog \citep{CHIME2nd2026}
and discuss future prospects based on simulations.
Sections~\ref{sec:discussion}
provide the summary and discussion.

\section{Method} \label{sec:method}

%overview of section
The angular CC between the sky positions
of DM-binned FRBs and redshift-binned galaxies provides
the probability distribution function (PDF) of DM at each redshift bin.
In Section~\ref{sec:positional}, we define the angular
CC and briefly demonstrate how the PDF is derived from it.
The peak of the PDF in each redshift bin traces the $\DM$-$z$ relation.
Therefore, the slope of the relation allows us to constrain H0.
Using the PDF, we then estimate the Hubble constant;
the specific model employed in our analysis 
is introduced in Section~\ref{sec:theoretical}.
Finally, Section~\ref{sec:data} describes the
data and statistical methods used in this study.

%DM
The observed DM, $\DM_{\rm obs}$, can be decomposed into several 
distinct contributions:
\begin{eqnarray}
  \DM_{\rm obs} = \DM_{\rm gal} + \DM_{\rm cosmic} + \frac{\DM_{\rm host}}{1+z},
  \label{eq:DM_3}
\end{eqnarray}
where $z$ is redshift, and $\DM_{\rm gal}$, $\DM_{\rm cosmic}$, and 
$\DM_{\rm host}$ represent the contributions from the 
Galactic interstellar matter (ISM) and halo, the cosmic web 
between the host galaxy and the Milky Way,
and the host galaxy in the source frame, respectively.
For the Galactic ISM, we use YMW16 model
\citep{YaoMan2017}, and for the 
Galactic halo, we adopt a constant value of $40\,{\rm pc\, cm^{-3}}$ 
\citep{ProZhe2019,YamTot2020,Cook2023,LiuWei2026}.
We define the extragalactic DM as
$\DM_{\rm ext} = \DM_{\rm obs}-\DM_{\rm gal}$.
The mean cosmic DM, $\langle \DM_{\rm cosmic}\rangle$,
is given by \citep{Iok2003,Ino2004},
\begin{eqnarray}
  \langle \DM_{\rm cosmic}\rangle
  &=& \frac{3c}{8\pi Gm_p}H_0 f_{\rm IGM}\Omega_{\rm b} (Y_{\rm H}+\frac{1}{2}Y_{\rm He})\nonumber\\
  &~&\times \int_0^zdz'\frac{1+z'}{\sqrt{\Omega_{\rm m}(1+z')^3+\Omega_\Lambda}},
\label{eq:DM_z}
\end{eqnarray}
where $c$, $G$, $m_p$, $f_{\rm IGM}$, $ Y_{\rm H}$, $Y_{\rm He}$, $\Omega_{\rm m}$, $\Omega_{\rm b},$ and $\Omega_\Lambda$
denote the speed of light
in vacuum, the gravitational constant, the mass of a proton,
the baryon fraction in the IGM, the mass fractions of hydrogen and helium,
and the cosmological density parameters for matter, baryons,
and dark energy. In this paper, we assume
$Y_{\rm H} = 3/4, Y_{\rm He}=1/4$ \citep{Mac2020},
$f_{\rm IGM} = 0.85$ \citep{CorOck2022}, 
$\Omega_{\rm b} h^2 =0.022383$, where $H_0 =100h\,\mathrm{km\,s^{-1}Mpc^{-1}}$,
$\Omega_{\rm m}=0.3158$, and $\Omega_{\rm \Lambda}=1-\Omega_{\rm m}$
\citep{PlanckVI2020}.

\subsection{Positional Angular Cross-Correlation}\label{sec:positional}

%overview of subsection
In this subsection, we describe the angular CC between the sky positions of FRBs and galaxies. The total ranges of 
$\DM_{\rm ext}$ and redshift are divided into discrete bins, denoted 
by ${\bf DM}_{{\rm ext},i}=(\DM_{{\rm ext},i},\,\DM_{{\rm ext},i+1}]$ and 
${\bm z}_j = (z_j,\,z_{j+1}$], respectively.
From the CC between the sky positions of FRBs in 
${\bf DM}_{{\rm ext},i}$ and
galaxies in ${\bm z}_j$, one can estimate the PDF of $\DM_{\rm ext}$ 
at a given redshift bin,
$P_\mathrm{f}({\bf DM}_{{\rm ext},i}|{\bm z}_j,{\bm \Theta})$,
where ${\bm \Theta}$ denotes the set of cosmological parameters. 
Further details of the derivation are 
provided in Appendix~\ref{sec:appendix_ang}.

%definition and interpretetion of the cross correlation 
The angular cross-power spectrum 
$C_\ell^{\rm fg}({\bf DM}_{{\rm ext},i}, {\bm z}_j)$, serves as a Fourier-space
statistic that measures the correlation between the positions of 
FRBs and galaxies. Under the assumption of statistical isotropy, the sky
cross-power spectrum is defined by
\begin{eqnarray}
    \langle \Delta N_{\ell m}^{\rm f}({\bf DM}_{{\rm ext},i})
    \Delta N_{\ell' m'}^{\rm g\,*}({\bm z}_j)\rangle
    = C_\ell^{\rm fg}({\bf DM}_{{\rm ext},i}, {\bm z}_j)  \delta_{\ell \ell'}\delta_{mm'},
    \nonumber\\
    \label{eq:def_of_Clfg}
\end{eqnarray}
where $\langle~\rangle$ represents the ensemble average
over the overdensity fields, and
$\Delta N_{\ell m}^{\rm Y}({\bm A}_Y)$ (${\rm Y} \in {\rm \{f,g\}}$, 
${\bf A}_{\rm f} = {\bf DM}_{{\rm ext},i}$, and ${\bf A}_{\rm g} = {\bm z}_j$)
are the spherical harmonic coefficients of the overdensity field 
of FRBs ($Y={\rm f}$) and galaxies ($Y={\rm g}$).
The Kronecker deltas
$\delta_{\ell \ell'},\,\delta_{mm'}$, arises from 
statistical isotropy of the Universe.
A strong angular CC signal indicates that 
FRBs in ${\bf DM}_{{\rm ext},i}$ share the same dark matter halo
as the galaxies in $ {\bm z}_j$ \citep{RafSmi2021}.
Therefore, they enable the determination of the 
DM distribution for a specific redshift bin
\cite[see also][]{PenYu2025},
similar to clustering-based redshift estimation 
\citep{MenScr2013}
and to the approach proposed for standard sirens \citep{Ogu2016}.

%Probability distribution
Based on the angular cross-power spectrum, we can evaluate the 
PDF of ${\bf DM}_{{\rm ext},i}$ for a given ${\bm z}_j$.
For a specific set of cosmological parameters
and assumed $\DM_{\rm host}$, the 
$\DM_{\rm ext}$ values of FRBs at ${\bm z}_j$ span a range of $\DM_{\rm ext}$ around the predicted mean. Their spatial clustering with galaxies at the same redshift enhances the cross-correlation signal in the corresponding ${\bf DM}_{{\rm ext},i}$ bins.
This statistical link allows us to associate FRBs
in DM bins with their corresponding redshift bins.
As shown in Appendix \ref{sec:appendix_ang},
this relationship between 
$C_\ell^{\rm fg}({\bf DM}_{{\rm ext},i}, {\bm z}_j)$
and $P_{\rm f}({\bf DM}_{{\rm ext},i}|{\bm z}_j,{\bm \Theta})$, 
is expressed as,
\begin{eqnarray}
P_{\rm f}({\bf DM}_{{\rm ext},i}|{\bm z}_j,{\bm \Theta} ) 
\propto C_{\ell}^{\rm fg}({\bf DM}_{{\rm ext},i},{\bm z}_j )\, 
\bar{N}_{\rm f}({\bf DM}_{{\rm ext},i}),
\label{eq:PDF_cross}
\end{eqnarray}
where $\bar{N}_{\rm f}({\bf DM}_{{\rm ext},i})$ is the number of 
FRBs in ${\bf DM}_{{\rm ext},i}$.
Consequently, the angular cross-power spectrum 
encodes information about the PDF in the \DM--$z$ space.

\subsection{Theoretical Model}\label{sec:theoretical}

%overview of subsection
The PDF of $\DM_{\rm ext}$ is defined as the convolution 
of the $\DM_{\rm cosmic}$ and $\DM_{\rm host}$ PDFs.
Assuming a redshift-independent log-normal distribution
for $\DM_{\rm host}$, the PDF of $\DM_{\rm ext}$ depends on the cosmological 
parameters through the mean value of $\DM_{\rm cosmic}$.
We estimate these cosmological parameters by 
fitting the modeled PDF to the observed $\DM_{\rm ext}$ distribution.

%DM cosmic
The $\DM_{\rm cosmic}$ exhibits a skewed distribution, 
characterized by an extended tail toward higher DM values 
\citep{Mcq2014,ProZhe2019}.
The PDF of $\DM_{\rm cosmic}$ is assumed to be
\citep{Mac2020}
\begin{eqnarray}
  P_{\rm cosmic}(\DM_{\rm cosmic}) =
  \frac{1}{\langle \DM_{\rm cosmic}\rangle}\,
  p_\Delta\left(\frac{\DM_{\rm cosmic}}{\langle \DM_{\rm cosmic}\rangle}\right),
  \label{eq:PDF_cosmic}
\end{eqnarray}
where 
\begin{eqnarray}
 p_\Delta(x) = A_0x^{-\beta}\exp\left[-\frac{(x^{-\alpha}-C_0)^2}{2\alpha^2\sigma_{\rm cosmic}^2}\right] ~~~(x>0),
 \label{eq:pdf_delta}
\end{eqnarray}
and $\langle \DM_{\rm cosmic}\rangle$ is the mean DM derived 
from Equation~(\ref{eq:DM_z}). $C_0$ is determined such that 
the mean value of $x$ equals unity, $A_0$ is the normalization factor, 
and $\alpha, \beta, \sigma_{\rm cosmic}$ are model parameters.
Following \cite{Mac2020}, we adopt $\alpha = \beta = 3$,
which has been shown to provide a good fit to the simulated PDF.
The parameter $\sigma_{\rm cosmic}$ represents the fluctuations
in $\DM_{\rm cosmic}$ and depends on the redshift as
\begin{eqnarray}
 \sigma_{\rm cosmic} = Fz^{-0.5},\label{eq:sigmaF}
\end{eqnarray}
where $F$ is constant and $z$-dependence arises from 
line-of-sight averaging of DM contributed 
by galactic halo (\citealp{Mcq2014,Mac2020}; see also \citealp{ZhuKal2026}).
In this paper, $F$ is assumed to be a free parameter 
or a fixed parameter.

%DM_host
The PDF of $\DM_{\rm host}$ is assumed to follow a log-normal
distribution \citep[e.g.,][]{Mac2020}:
\begin{eqnarray}
 P_{\rm host}(\DM_{\rm host}) &=& \frac{1}{\sqrt{2\pi \sigma_{\rm host}^2}\DM_{\rm host}}\nonumber\\
&&\times \exp\left[-\frac{\left(
\ln \overline{\DM}_{\rm host}-\mu_{\rm host}\right)^2}{2\sigma_{\rm host}^2}\right],
 \label{eq:PDF_host}
\end{eqnarray}
where $\overline{\DM}_{\rm host} = \DM_{\rm host}/(\mathrm{pc\, cm^{-3}})$,
and the parameters $\sigma_{\rm host}$ and $\mu_{\rm host}$ 
denote the dispersion and the location parameter of the PDF, respectively.
In this study, we assume that 
both $\sigma_{\rm host}$ and $\mu_{\rm host}$ are constant parameters,
although potential redshift dependence has been discussed 
\citep[e.g.,][]{TakIok2025,AchBen2025}.

%DONE
%PDF of DM_ext
The theoretical PDF for $\DM_{\rm ext}$ is derived from 
the convolution of Equations~(\ref{eq:PDF_cosmic}) and 
(\ref{eq:PDF_host}).
The PDF of $\DM_{\rm ext}$ is expressed as
\begin{eqnarray}
  P_{\rm ext}(\DM_{\rm ext}) &=& \int_0^{\DM_{\rm ext}(1+z)}d\DM_{\rm host}\,
  P_{\rm host}(\DM_{\rm host})\nonumber\\
  &~&\times P_{\rm cosmic}\left(\DM_{\rm ext}- \frac{\DM_{\rm host}}{1+z}\right).
  \label{eq:P_ext_conv}
\end{eqnarray}
Because $\langle \DM_{\rm cosmic}\rangle$ is a function of 
both redshfit $z$ and the cosmological parameters ${\bm \Theta}$
(see Equation~\ref{eq:DM_z}),
the PDFs of $\DM_{\rm cosmic}$ and $\DM_{\rm ext}$ for a given redshift consequently
depends on ${\bm \Theta}$.
We denote this conditional probability distribution as
$P_{\rm ext}(\DM_{\rm ext}|z,{\bm \Theta})$.
Within a sufficiently narrow redshift bin, the FRB number density 
can be assumed constant,\footnote{
We will confirm this in Section~\ref{sec:simulation} 
by showing that the Hubble constant is well estimated 
under this assumption for mock FRB samples.}
and the PDF for a given grid
%a specific DM bin ($\DM_{\rm ext}\in {\bf DM}_i$) and redshift bin ($z\in {\bm z}_j$) 
$({\bf DM}_{{\rm ext},i},{\bm z}_j)$ is given by 
\begin{eqnarray}
 &&P_{\rm ext}^{\rm grid}({\bf DM}_{{\rm ext},i}|{\bm z}_j,{\bm \Theta}) 
 \nonumber\\
  &&~~~~~~\propto 
    \int_{\DM_{{\rm ext},i}}^{\DM_{{\rm ext},i+1}}
  d\DM \,\int_{z_j}^{z_{j+1}}dz \,P_{\rm ext}(\DM|z,{\bm \Theta}).
  \nonumber\\
  \label{eq:PDF_ext_bin}
\end{eqnarray}
The cosmological parameters are 
estimated by maximizing the log-likelihood between
the observed PDF (Equation~\ref{eq:PDF_cross}) and
the modeled PDF (Equation~\ref{eq:PDF_ext_bin}).

\subsection{Data and Statistical Methods}\label{sec:data}

%overview of this section
We apply this method to FRBs from the Second CHIME/FRB
Catalog \citep{CHIME2nd2026} and galaxies from the Dark
Energy Spectroscopic Instrument (DESI) Legacy Imaging
Survey (LIS) \citep{DESILIS2019}.
Canadian Hydrogen Intensity Mapping Experiment (CHIME)
\citep{CHIMEover2018,CHIME2nd2026}
is a radio telescope that scans the Northern
Hemisphere sky, 
while DESI LIS is a wide-field photometric survey.
Their large sample sizes and extensive survey areas 
are advantageous for enhancing the CC 
signal.
Detailed sample selection criteria
for both FRBs and galaxies are as follows.

%CHIME
We utilize 1,331 FRB sources from the Second CHIME/FRB Catalog 
after the following selection criteria:
(1) repeaters are treated as a single source;
(2) events with \texttt{excluded\_flag=1} or 
\texttt{citizen\_science\_flag=1} are excluded;
(3) the localization error is required to be less than $0.3\tcdegree$;
(4) the signal-to-noise 
ratio, \texttt{bonsai\_snr} 
is larger than 10, following \citet{CHIME2nd2026};
(5)FRBs are 
spatially overlapping with the galaxy survey area,
Declination$>32.375\tcdegree$ and Galactic latitude$>17\tcdegree$
(see also condition I for galaxies).
The typical localization precision of 
CHIME intensity data
is $\sim 0.2\tcdegree$, which corresponds to a multipole 
of $\ell \sim 1000$.\footnote{
The characteristic angular scale for a given 
multipole $\ell$ is about $\pi/\ell$.}

%DESI
For the galaxy sample, we utilize the DESI LIS with 
photometric redshift given by \cite{ZhoFer2023}.
Our analysis is restricted to the North field of 
DESI LIS Data Release 8; the South field,
observed with different telescopes, is excluded
to mitigate potential systematic uncertainties.
We select the Bright Galaxy Samples (BGS) 
following the DESI color selection criteria 
and data quality masks, including
both ``faint''  and ``bright'' components\footnote{
The ``faint'' samples are BGS galaxies whose $r$-band magnitude lies between 19.5 and 20, 
and the ``bright'' samples are ones whose $r$-band magnitude is lower than 19.5.
} \citep{DESIBGS2020}. 
The following additional criteria are applied to the 
BGS samples: 
(I) the Northern survey footprint 
(see condition 5 for FRBs);
(II) a photometric redshift uncertainty of less 
than 0.08, following \cite{RafSmi2021}.
A total of 6,341,654 BGSs are used in our analysis.

%random catalo
The mean surface densities of FRBs and galaxies, which we use to compute their overdensities, are obtained as follows.
The average number densities of FRBs and galaxies
are obtained as follows. Since the overdensity, 
$\Delta N^{\rm Y}_{lm}({\bf A}_{\rm Y})$ (see Equation~\ref{eq:def_of_Clfg}), 
is the deviation from the average number density,
an estimate of their average number densities
including the instrumental selection effects
is required.
For galaxies, we utilize the official DESI
random catalog for the North BGS field
\citep{MyeMou2023}.
For FRBs, we generate random catalogs including 1,000,000
times observed FRB samples by randomizing the 
Right Ascension of the observed FRBs \citep{RafSmi2021}.

%Matched filtering
We employ a matched-filter approach to estimate
the CC amplitude by integrating over multipoles $\ell$
\citep{RafSmi2021,WanMas2025}.
The cross-power spectrum is modeled using
a Gaussian template, $C_l^{\rm fg} = A e^{-\ell^2/L^2}$,
where $A$ is 
the amplitude 
and $L$ represents the characteristic scale of the 
template.
In this study, we assume 
$L=600$ to maximize the detection significance. We base this choice solely on  mock-FRB simulations using the DESI BGS catalog (see also Section~\ref{sec:simulation}).\footnote{ 
\cite{RafSmi2021} detected an FRB--galaxy CC at $0.3\lesssim z\lesssim0.5$ and used a template with $L=1000$ to characterize its one-halo term.
The optimal value of $L$ depends on the typical redshift of FRBs contributing to the signal, and we selected $L$ for our sample using mock FRB catalogs.}
Although the optimal $L$ varies with redshift, 
we fixed $L$ to a constant value 
in order to mitigate the look-elsewhere effect.

\begin{figure}
\includegraphics[width = 0.5\textwidth]{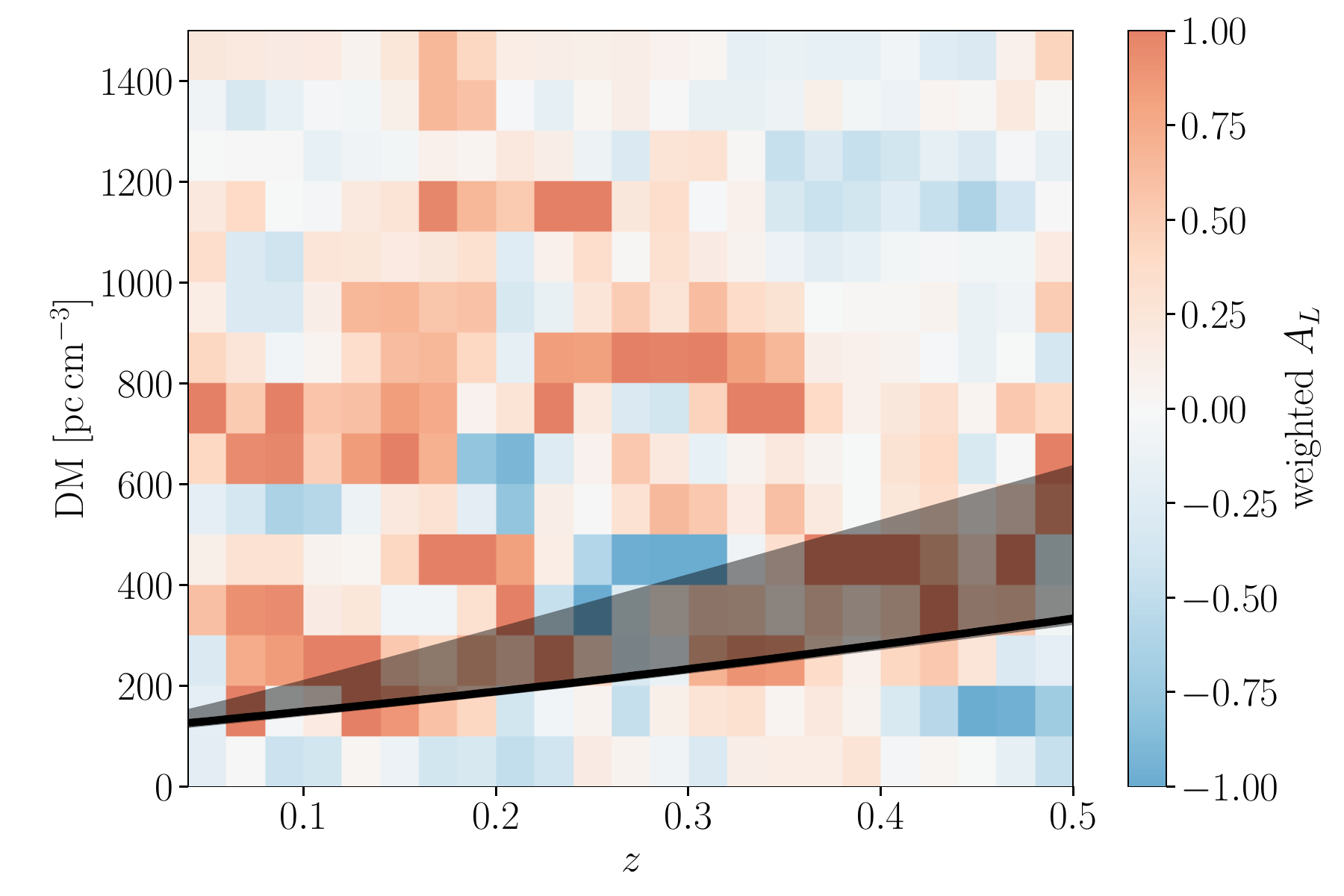}
\caption{Optimal estimator values multiplied by the FRB number in each DM, 
normalized by the maximum over DM at each redshift.
The black curve shows the mode of $P({\rm DM}\mid z)$ evaluated at the best-fit parameters. The shaded band spans the 16th to 84th percentiles of this distribution at each redshift.}
\label{fig:al}
\end{figure}

%optimal estimator and fitting process
To maximize the signal-to-noise ratio (SNR),
we follow \cite{RafSmi2021} and employ an optimal estimator
that weights each multipole $\ell$ by its inverse variance
\citep[see][for details]{RafSmi2021}.
Under an assumed characteristic scale $L$,
the optimal estimator for $A$ is given by,
\begin{eqnarray}
  A_L = \frac{\sum_{\ell}(2\ell+1)e^{-\ell^2/L^2}C_\ell^{\rm fg}(C_\ell^{\rm gg})^{-1}}
        {\sum_{\ell}(2\ell+1)e^{-2\ell^2/L^2}(C_\ell^{\rm gg})^{-1}},
        \label{eq:A_L}
\end{eqnarray}
where $C_\ell^{\rm gg}$ is the galaxy auto-power spectrum and
the summation with respect to $\ell$ is
performed within $100\leq\ell\leq2000$ in this study.
The SNR of the optimal estimator is defined as 
\begin{eqnarray}
  {\rm SNR}_L = \frac{A_L}{{\rm Var}(\tilde{A}_{L})^{1/2}},
\end{eqnarray}
where $\tilde{A}_{L}$ denotes the optimal estimators 
evaluated for FRB samples with randomized right ascensions.
We used 4,000 such realizations to estimate 
the variance in each $(\mathrm{DM}, z)$ bin for the SNR calculation and the 
full covariance matrix of $A_{L}$ across bins for the MCMC analysis later.
Figure~\ref{fig:al} shows the estimated $A_{L}$ multiplied by the FRB number density and normalized to a maximum of unity over DM at each redshift (see Equation~\ref{eq:PDF_cross}).

These statistical signals are calculated
for all combinations of DM and redshift bins
and $P_{\rm f}({\bf DM}_{{\rm ext},i}|{\bm z}_j,{\bm \Theta})$ are evaluated
(see Equation~\ref{eq:PDF_cross}).
Since $A_L$ can take negative values due to 
statistical fluctuations, the PDF of $\DM$ cannot be properly normalized.
To address this, we assume a constant amplitude for 
each redshift bin and 
marginalize over it using a flat prior, treating the amplitude as a nuisance parameter.

%parameter range, parameters
The parameters used in this study are as follows.
Our samples consist of galaxies at $z=0.04$--$0.5$,
a range defined where the galaxy count is above 
$\sim10\%$ of its peak ($\sim 380,000$).
The redshift range is uniformly divided into 23 bins,
with $\Delta z = 0.02$.
We constructed DM bins with a width of $100~{\rm pc\,cm^{-3}}$ 
and used the range of 
$0 < {\rm DM} \leq 1500~{\rm pc\,cm^{-3}}$. This corresponds to excluding the DM bins populated only by FRBs in the highest (3\%) tails of the FRB sample. 
We estimated the number-density distributions of FRBs and galaxies using a Gaussian kernel density estimator, 
adopting Gaussian kernel bandwidths of $50~{\rm pc\,cm^{-3}}$ and $0.01$ in the DM and redshift directions, respectively.
The dependence on these parameters is discussed in Appendix~\ref{sec:appendix_sim}.

We use Markov chain Monte Carlo (MCMC) to constrain the Hubble constant and the parameters of the FRB DM model.
%We write the Hubble constant as $H_0 =100h\,\mathrm{km\,s^{-1}Mpc^{-1}}$.
The parameters $h,\, \mu_{\rm host}$, and $\sigma_{\rm host}$
(Equations~\ref{eq:DM_z}, \ref{eq:PDF_cosmic}, 
and \ref{eq:PDF_host}) are treated as free parameters,
and constrained using the MCMC method.
Meanwhile, $F$ is either a free parameter or fixed at $F=10^{-0.75}\simeq0.18$ 
\citep{BapPro2024}.
We adopt flat priors: $h\in[0.1,1.3]$,
$\mu_{\rm host}\in[\ln 20,\ln400]$,
$\sigma_{\rm host} \in[10^{-2},1.0]$,
and $F \in[10^{-2},1.0]$.
The dependence on these priors is discussed in Appendix~\ref{sec:appendix_sim}.

\section{Result} \label{sec:result}

%overview
In this section, we present the application of our method to
the Second CHIME/FRB Catalog and DESI LIS galaxy samples.
To further demonstrate the utility of our method, we also present 
the future prospects of this approach through a mock analysis 
including 1, 10, and 30 times more FRB samples compared with 
the Second CHIME/FRB Catalog.
These results highlight the current performance of the 
CC method and its strong potential for precision cosmology 
in the coming decade. 

\subsection{Results with the Second CHIME/FRB Catalog}\label{sec:chime}

\begin{figure}
\includegraphics[width = 0.5\textwidth]{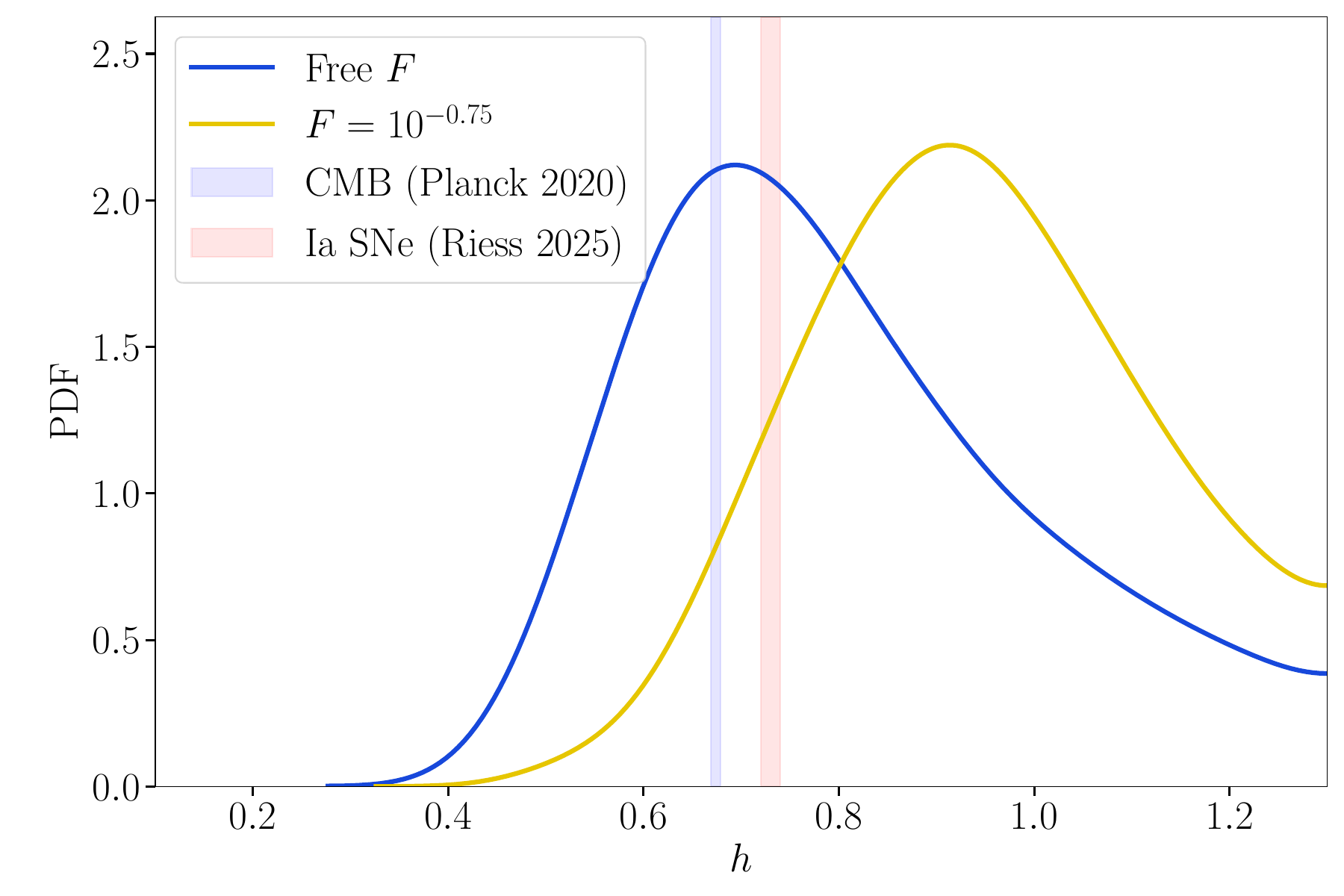}
\caption{Posterior distribution of the Hubble constant 
measured by the second CHIME/FRB catalog and DESI LIS galaxy samples.
The blue and yellow lines show the posterior
for free-$F$ case and fixed-$F$ cases, respectively.
The blue and red shaded regions represent the Hubble constant
measured by the CMB and type SNIa \citep{PlanckVI2020,RieAda2025,RieYua2022}.}
\label{fig:fig1}
\end{figure}

%overview
Figure~\ref{fig:fig1} shows the posterior distribution of 
the estimated Hubble constant.
The estimated Hubble constants are
$h=0.767^{+0.250}_{-0.162}$ and $h=0.931^{+0.188}_{-0.169}$
(median and $1\sigma$ uncertainties)
for free-$F$ and 
fixed-$F$ ($F=10^{-0.75}$, \citealp{BapPro2024}) cases, respectively.

\begin{figure*}
\begin{center}
\includegraphics[width = 0.8\textwidth]{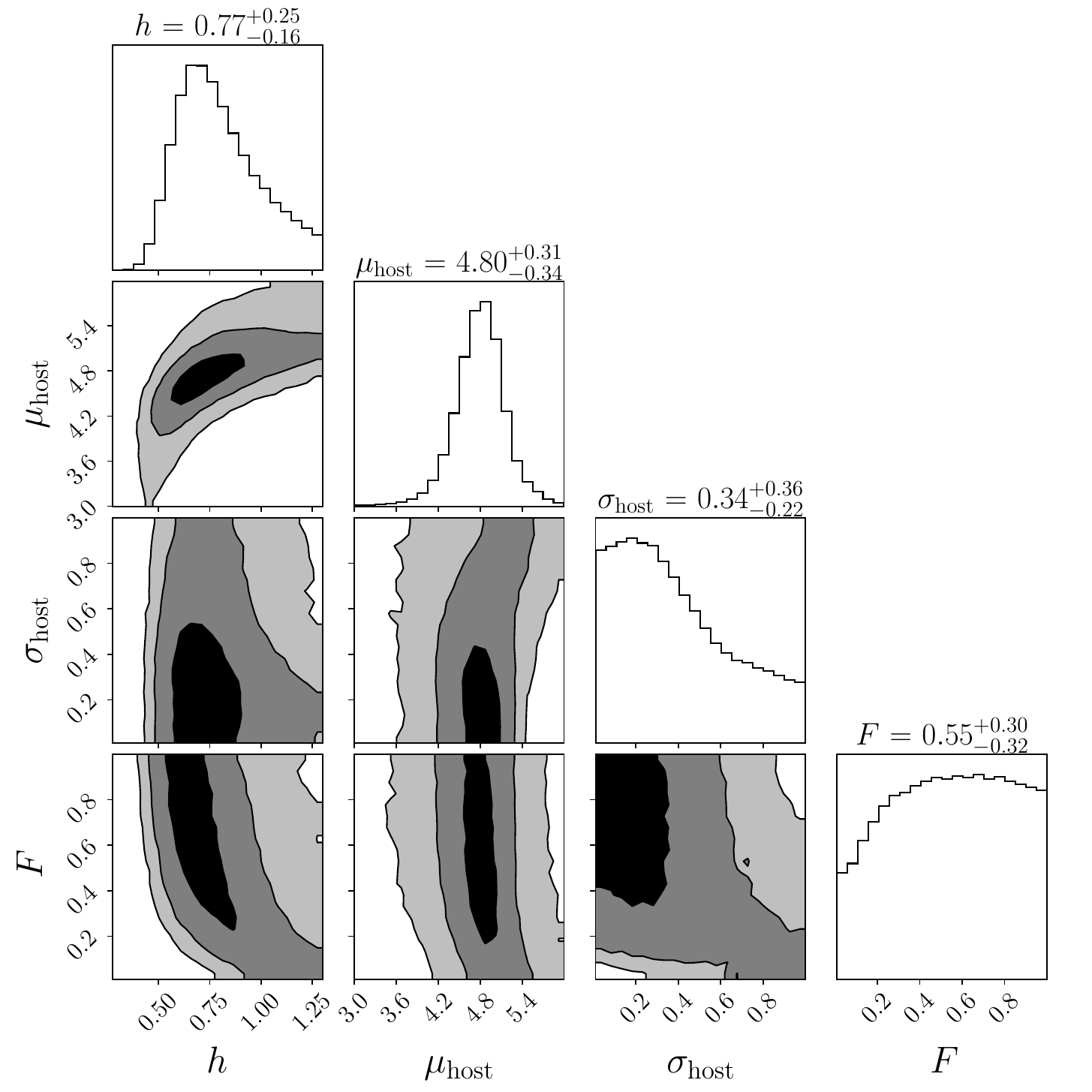}
\caption{Posterior PDFs for the model parameters.
The color contours represent the 39.3\%, 86.5\%,
and 98.9\% credible intervals, corresponding to the 
$1\sigma$, $2\sigma$, $3\sigma$ levels 
for a 2D Gaussian distribution, respectively.
The values at the top of the histogram show 
mean value and 68.3\% credible intervals ($1\sigma$ error)
for the assumed prior range.
\label{fig:fig2}}
\end{center}
\end{figure*}

%The obtained PDF is skewed, and the error is smaller below the peak than above the peak.
With the assumed flat prior distribution, the PDFs
do not converge to zero at $h=1.3$,
suggesting the difficulty of determining the Hubble 
constant using the current data set. 
Under the assumed prior, 
the accuracies are about 
27\% (free-$F$) and 19\% (fixed-$F$)
while 
these values depend on the prior (see also Figure~\ref{fig:fig2}).
Although the estimated 
values hint the preference of 
the Hubble constant observed from SNIa,
it is 
challenging to determine which value is preferred with the current data. 
This is because of the large uncertainty 
of other estimated parameters (Figure~\ref{fig:fig2}).
Estimated Hubble constant and assumed parameters are summarized in 
Table~\ref{tab:Hubble}.

\begin{deluxetable}{cccc}
\tablewidth{\textwidth}
\tablecaption{Hubble constants $h$ estimated by the Second
CHIME/FRB Catalog (CHIME) and mock FRBs (Simulation
with $h=0.7318$, $F=10^{-0.75}$).
$f_{\rm n_{\rm FRB}}$ is the ratio of the number of FRBs to the number of FRBs in the 
Second CHIME/FRB Catalog.
\label{tab:Hubble}}
\tablehead{
\colhead{FRB data}&
\colhead{$f_{\rm n_{\rm FRB}}$} &
\colhead{$F$}&
\colhead{Estimated $h$}
}
\startdata
CHIME &  -- & free & 
$0.767^{+0.250}_{-0.162}$ \\
CHIME &  -- & $10^{-0.75}$ &
$0.931^{+0.188}_{-0.169}$\\
\tableline
Simulation  & 1 & free &  
$0.786^{+0.222}_{-0.162}$\\
Simulation  & 1 & $10^{-0.75}$  &  
$0.870^{+0.176}_{-0.138}$ \\
Simulation & 10 & free  &  
$0.667^{+0.108}_{-0.096}$\\
Simulation  & 10 & $10^{-0.75}$ &  
$0.687^{+0.053}_{-0.044}$\\
Simulation  & 30 &  free  & 
$0.661^{+0.083}_{-0.057}$ \\
Simulation  & 30 & $10^{-0.75}$ &  
$0.796^{+0.040}_{-0.037}$ \\
\enddata
\end{deluxetable}

Figure~\ref{fig:fig2} shows the corner plot 
of $h,\, \mu_{\rm host}$, $\sigma_{\rm host}$, and 
$F$ for the free-$F$ case.
For $\mu_{\rm host}$, 
the median of PDF is at $\mu_{\rm host} = 4.8$ ($e^{\mu_{\rm host}} \sim 120$).
Both $\sigma_{\rm host}$ and 
$F$ are not constrained by 
the current data. $h$ is 
correlated with $\mu_{\rm host}$:
smaller $h$ is preferred for smaller $\mu_{\rm host}$
\citep[e.g.,][]{Mac2020}.
$h$ is also correlated with $F$: smaller $h$ is preferred for larger $F$,
which is in the same 
trend as suggested from a previous study \citep{BapPro2024}.  
These correlations in Figure~\ref{fig:fig2} are
reasonable and also observed in the following simulations.
We note that the estimated Hubble constant can be affected by the
prior because both $\sigma_{\rm host}$ and $F$ are not converged at the 
edge of the prior range (see also Section~\ref{sec:discussion} and Appendix~\ref{sec:appendix_sim}). This prior dependence can be solved with a larger number of FRBs in the future (Section~\ref{sec:simulation}).

%significance of the signal
The detection significance is determined from 
the $p$-value of the observed Bayes factors.
To evaluate the significance of our model, we compare the log Bayes factor of the original data with the distribution of log Bayes factors obtained from shuffled tests, 
in which 
the Right Ascension of FRBs are shuffled.
While 4,000 random FRB realizations were used to estimate the covariance matrix in the MCMC, for the $p$-value estimation we divided them into two subsets, using 3,000 to estimate the covariance matrix and the remaining 1,000 for the shuffled tests.
We evaluated the log Bayes factor for the 1,000 shuffled realizations and estimated a $p$-value of $p=0.014\pm0.004$ for the free-$F$ case and $p=0.010\pm0.003$ for the fixed-$F$ case. 
In both cases, the shuffle test disfavors the null hypothesis of no FRB--galaxy CC at one-sided Gaussian-equivalent significances of $2.2\sigma$ and $2.3\sigma$, respectively.

\subsection{Future Prospects via Simulations}\label{sec:simulation}

\begin{figure}
\includegraphics[width = 0.5\textwidth]{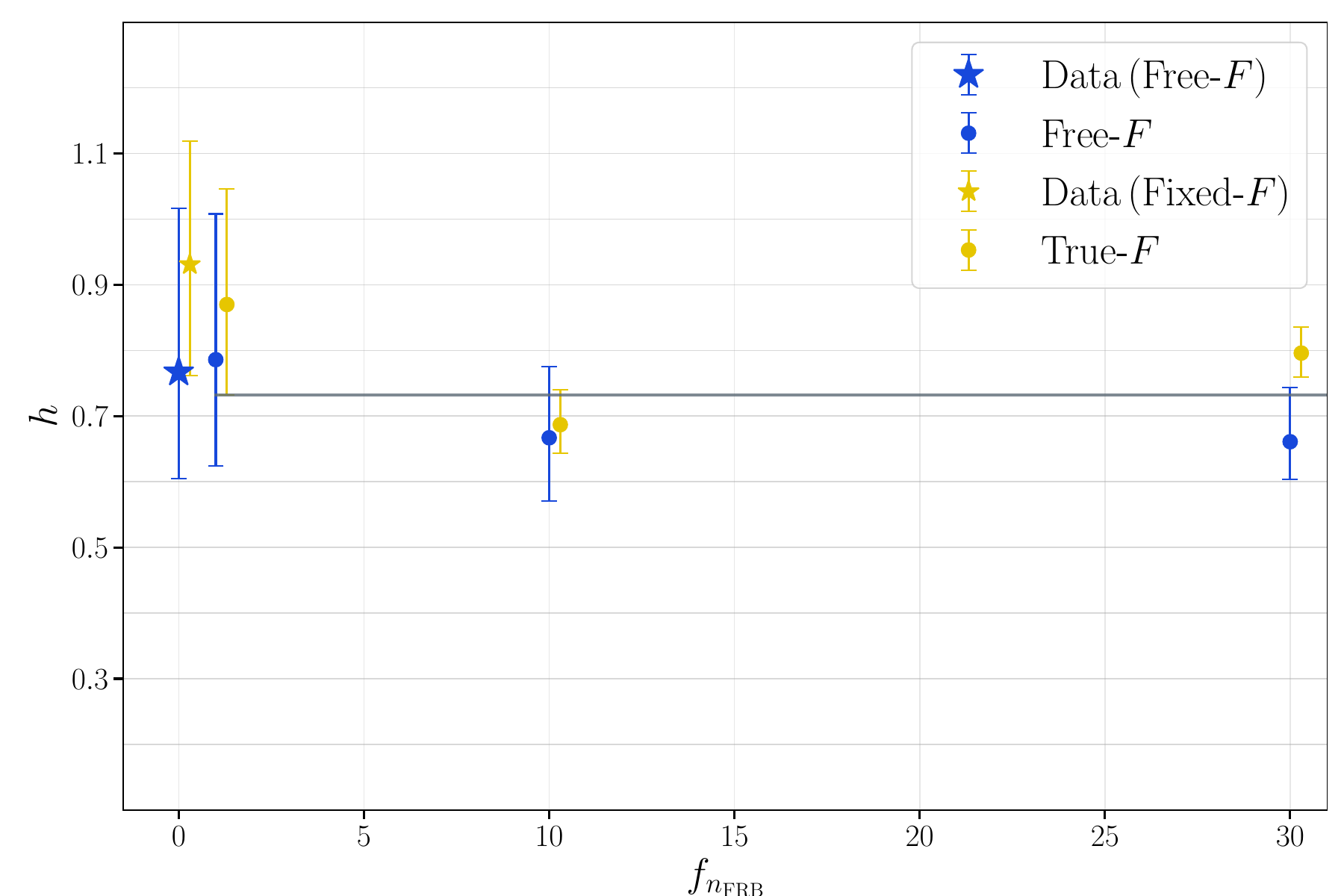}
\caption{Estimated $h$ by $f_{\rm n_{\rm FRB}}$ times more mock FRB samples
than the Second CHIME/FRB Catalog.
The blue and yellow markers represent the free-$F$ and fixed-$F$ cases, respectively. The yellow markers are slightly shifted to the right for clarity.
The star markers at $f_{n_\mathrm{FRB}}\simeq 0$ are the results with the current CHIME data for reference. The 
gray line is the assumed Hubble constant,
$h=0.7318$, in the simulation. 
We note that the Hubble constant corresponding to the star markers is unknown, and thus these points have no direct correspondence to the gray line.
\label{fig:fig3}}
\end{figure}

%overview
To clarify the potential of this method with future FRB samples, we 
perform simulations using mock FRB samples.
We generate mock FRB samples with 
$1, \,10,$ and $30$ times more FRBs than 
the Second CHIME Catalog.
We apply our method to these samples and 
evaluate the expected precision of the estimated Hubble constant.

%mock FRBs
To generate mock FRB samples that closely mimic observations, we employ a 
data-driven sampling procedure. 
First, from the observed DM distribution in the Second CHIME/FRB Catalog,
we estimate the FRB redshift distribution
using Equation~(\ref{eq:DM_z}) with
$h=0.7318$ and sample 
galaxy redshifts to match this distribution.
%For each sampled redshift, from the BGS samples in the DESI galaxy catalog,
%we assign host galaxies assuming that the FRB rate is proportional to their 
%$g$-band luminosities (see Appendix~\ref{sec:appendix_sim} for different assumptions).
To account for 
the galaxy-survey completeness, we also generate
FRBs whose hosts are not listed in the galaxy catalog.
For simplicity, we adopt the 1st percentile of the luminosity distribution
at each redshift as an approximate lower luminosity threshold for the simulation.
Using a power-law luminosity function with a cut-off 
for BGS \citep{MooCol2026}, 
we evaluate the fraction of galaxies below this limit.
For each sampled redshift, 
host positions are then sampled either from the catalog or assigned 
random coordinates based on this fraction.
In this selection, 
we assume
%assign host galaxies assuming 
that the FRB rate is proportional to their 
$g$-band luminosities (see Appendix~\ref{sec:appendix_sim} for different assumptions).\footnote{
Since the purpose of this simulation is to illustrate the expected future statistical precision, we adopt a simplified linear approximation for the K-correction to the luminosity based on Figure~4 and Equation~(4) in \cite{MooCol2026}. Given that the simulation reproduces an uncertainty comparable to that obtained from the current data, we consider this approximation sufficient for the purpose of this forecast.}
Finally, positional uncertainty is modeled as a Gaussian 
distribution with $0.1$ degree uncertainty, 
and mock DM values are assigned using 
Equations~(\ref{eq:P_ext_conv}).
See Section~\ref{sec:discussion} and Appendix~\ref{sec:appendix_sim} for a discussion on 
potential modifications of the model.

%result with simulation
The estimated Hubble constants are shown in Table~\ref{tab:Hubble} and
Figure~\ref{fig:fig3}.
In Figure~\ref{fig:fig3}, the horizontal axis shows $f_{n_{\rm FRB}}$, 
which represents the ratio of the number of simulated FRBs to that of the Second CHIME/FRB Catalog.
The vertical axis shows the estimated Hubble constant, with error bars indicating the
$1\sigma$ uncertainties.
The different colors represent different assumptions for $F$.
The star marker around $f_{n_\mathrm{FRB}}=0$ indicates the results obtained using 
the current CHIME data set for comparison.
Under the assumed prior, the $1\sigma$ error for 
$f_{n_{\rm FRB}}=1$ case is 
roughly between 18--25\%, which is comparable to the estimation with the CHIME data
(see Figure~\ref{fig:fig1} and Table~\ref{tab:Hubble}). 
As a general trend, the estimation errors decrease as the number of FRBs increases, 
as expected. The errors are smaller in the fixed-$F$ case because the degeneracy between $h$
and $F$ is removed (see also Figure~\ref{fig:fig2}).
Conversely, in the free-$F$ case, this degeneracy also impacts the 
inferred value of $h$ (see Section~\ref{sec:discussion} for further details).
As summarized in Table~\ref{tab:Hubble}, achieving a $1\sigma$ uncertainty of 
roughly $10\%$ would require approximately 30 times 
the current sample size for the free $F$ case, whereas 
roughly $10$ times the sample is sufficient for the fixed-$F$ case.

\section{Summary and Discussion} \label{sec:discussion}
In this paper, we proposed 
a novel method to measure the Hubble constant using 
the spatial angular CC between 
the DM-binned FRBs and the redshift-binned galaxies.
For a given redshift, this CC is 
proportional to the PDF of DM 
specified by the cosmological parameters,
which enables measuring the Hubble constant 
using this spatial CC 
(Section~\ref{sec:method}).
By applying this method to the Second CHIME/FRB
Catalog and DESI LIS galaxy catalog, 
we put the constraint on the Hubble constant to be 
$H_0=76.7^{+25.0}_{-16.2}\,{\rm km\,s^{-1}\,Mpc^{-1}}$ for our fiducial case (Section~\ref{sec:result}).
The simulation shows that 
this observational accuracy will be 
improved to about 10 \%
for 30 times more FRB samples, demonstrating the importance of 
the application for future unlocalized FRB samples.

%h vs F
Some estimated parameters are degenerate in Figures~\ref{fig:fig2}.
First, we can observe the degeneracy between 
$h$ and $F$ \citep{BapPro2024}.
This degeneracy is due to the PDF of Equation~(\ref{eq:pdf_delta}).
For a larger $F$, 
the $\DM_{\rm cosmic}$ distribution broadens toward higher values, shifting its peak to lower values to compensate for the enhanced high-$\DM_{\rm cosmic}$ tail.
A smaller $H_0$ compensates for this shift by increasing the mean 
$\DM_{\rm cosmic}$ (Equation~\ref{eq:DM_z}),\footnote{
Since $\Omega_b H_0^2$ is fixed in this paper, 
$\langle DM_{\rm cosmic}\rangle\propto \Omega_bH_0\propto H_0{}^{-1}$.} 
resulting in the preference for a 
smaller $H_0$ at large $F$.
In addition, the higher precision in the fixed-$F$ cases compared to the free-$F$ cases is directly attributed to the fact that $h$--$F$ degeneracy does not need to be broken.
Independent measurements of $H_0$ and/or $F$ that do not rely on the $\DM$--$z$ relation 
may help break this degeneracy, with observed halo gas profiles offering a possible way to constrain $F$
\citep{SchGir2022}.
The degeneracy between $h$ and $\mu_{\rm host}$ is
due to the degeneracy between the intercept and the slope.
Over a limited redshift range in this study, 
a model with a larger $\DM$ intercept and smaller slope in $\DM$-$z$ plane
can look almost identical to one with a smaller intercept and larger slope.

%Under current data
With this method, it might be challenging to constrain $F$, the scatter in $\DM_{\rm cosmic}$.
For the $f_{\rm n_{\rm FRB}} = 30$ case, the estimated $F$ is $0.48^{+0.28}_{-0.22}$. While the uncertainty is slightly smaller than in the $f_{\rm n_{\rm FRB}} = 1$ case ($F=0.41^{+0.36}_{-0.28}$), the fractional uncertainty in $F$ is still about 50\%. This uncertainty limits the precision of the estimated $H_0$ through the $h$-$F$ degeneracy even in the $f_{\rm n_{\rm FRB}} = 30$ case. This degeneracy may be weakened with future FRB analyses that constrain $F$ independently of the $\DM$-$z$ relation.

%other uncertainties
In our analysis, some cosmological parameters ($\Omega_bH_0^2$, $\Omega_m$, and $f_{\rm IGM}$)
are assumed to be constant. In particular, the large uncertainty of $f_{\rm IGM}$, which 
is about 6\% \citep{CorOck2022}, significantly affects our estimation of $H_0$ if treated as a free parameter. Since the 
$\langle\DM_{\rm cosmic}\rangle$ is proportional to $f_{\rm IGM}/H_0$, 
the uncertainty of our fiducial case (free-$F$)
is about 27\% and that of future prospect (free-$F$, $f_{n_{\rm FRB}}=30$ case) reduces to about 12\%.

%
%color of galaxies and possible host
We assumed that the FRB rate is proportional to the $g$-band luminosity of galaxies for simplicity, serving as a simple proxy for their star formation rate.
Although additional factors such as host-galaxy metallicity \citep[e.g.,][]{YamHas2026,Dong2026} or
peculiar FRB hosts
(e.g., \citealp{KrePir2021,KirMar2022} for globular clusters;
\citealp{IokZha2020,WadIok2021,ZhaHu2025,HuZha2026} for binary scenario;
\citealp{Mic2021,KauKan2022,HsuHas2023} for merging galaxies) may 
also modulate the FRB rate 
in each galaxy, we adopt this simplified relation as a first step.
The degree of spatial clustering of galaxies varies with their color,
as blue (star-forming) galaxies tend to inhabit lower-density regions 
while red (old) galaxies favor higher-density environments 
\citep[e.g.,][]{Dre1980,SkiShe2006,ZehZhe2011,SurDur2021}.
Thus, altering the assumed FRB rate directly influences the 
inferred strength of the spatial CC.
It is also worth noting that \cite{RaoHas2026} suggest FRBs are 
preferentially located in lower-density environments.
To assess the systematic effect of the assumed FRB rate, we also conducted simulations in which the FRB rate is taken to be proportional to the $r$-band luminosity of galaxies, serving as a simple proxy for their total stellar mass.
For free-$F$ case, the estimated values are
$1.005^{+0.178}_{-0.254}$, $0.714^{+0.124}_{-0.104}$, and $0.718^{+0.106}_{-0.086}$ for 
$f_{\rm n_{\rm FRB}}=1$, $10$, and $30$ cases.
These errors are 
systematically larger than the $g$-band estimates
in Table~\ref{tab:Hubble} (See Appendix~\ref{sec:appendix_sim} for details).

%future prospects with different instrument, are, number dependence.
Our method can be applicable for upcoming observations, such as,
Canadian Hydrogen Observatory and Radio-transient Detector (CHORD) survey 
\citep{VanLiu2019}
and Square Kilometer Array (SKA)
\citep{MacKea2015,CurGaw2026}.
Although the number of detectable FRBs depends on the ambiguous FRB properties, 
such as luminosity function or redshift distribution \citep[e.g.,][]{HasGot2021}, 
these future FRB surveys are expected to detect thousands of FRBs per year 
($1490^{+5700}_{-860}$ for SKA-Low \citealp{CalJef2026};
roughly 25 FRBs per day for CHORD \citealp{VanLiu2019}).
Therefore, the case of 
$f_{n_\mathrm{FRB}} = 10$ 
could be achieved 
within several years under optimistic projections with these instruments.
Future joint analysis with these localized FRBs is also of interest.
A larger sample of localized FRBs with known redshifts could also provide an empirical calibration of the redshift distribution of unlocalized FRBs through FRB--galaxy positional CCs. Such a calibration would improve the DM–redshift relation and, ultimately, enable more precise constraints on $H_0$.
With larger samples of both localized and unlocalized FRB samples, our method will enable us to measure the Hubble constant accurately enough to distinguish the Hubble tension independent of the dispersion of $\DM_{\rm cosmic}$.
%
%
%THIS PARAGRAPH IS ABOUT 150 word
%summary

\begin{acknowledgments}
We thank 
Yi-Kuan Chiang, Ue-Li Pen,
Ryuichi Takahashi, and Po-Feng Wu
for useful discussions and comments.
This work is supported 
by JSPS KAKENHI Grant-in-Aid for Scientific Research 
No. JP25KJ0024 and No. JP25K17378 (T.W). 
T.W. acknowledges support from the Tohoku University Young Leaders Overseas Program.
The numerical calculations were carried out on the Heian 
at the Yukawa Institute for Theoretical Physics in Kyoto University.
TH acknowledges the support of National Science and Technology Council of Taiwan (NSTC) through grants 113-2112-M-005-009-MY3, 114-2123-M-001-002-, and 111-2112-M-005-018-MY3. SY acknowledges the support from the NSTC through grant numbers 113-2112-M-005-007-MY3 and 113-2811-M-005-006-.
\\

We also acknowledge the following facilities and institutions for providing the data used in this work:

We thank the CHIME/FRB Collaboration for making the Second CHIME/FRB Catalog publicly available.

%CHIME acknowledge
%DESI Scientific Publication Acknowledgment
%https://www.legacysurvey.org/acknowledgment/
The Legacy Surveys consist of three individual and complementary projects: the Dark Energy Camera Legacy Survey (DECaLS; Proposal ID \#2014B-0404; PIs: David Schlegel and Arjun Dey), the Beijing-Arizona Sky Survey (BASS; NOAO Prop. ID \#2015A-0801; PIs: Zhou Xu and Xiaohui Fan), and the Mayall z-band Legacy Survey (MzLS; Prop. ID \#2016A-0453; PI: Arjun Dey). DECaLS, BASS and MzLS together include data obtained, respectively, at the Blanco telescope, Cerro Tololo Inter-American Observatory, NSF’s NOIRLab; the Bok telescope, Steward Observatory, University of Arizona; and the Mayall telescope, Kitt Peak National Observatory, NOIRLab. Pipeline processing and analyses of the data were supported by NOIRLab and the Lawrence Berkeley National Laboratory (LBNL). The Legacy Surveys project is honored to be permitted to conduct astronomical research on Iolkam Du’ag (Kitt Peak), a mountain with particular significance to the Tohono O’odham Nation.

NOIRLab is operated by the Association of Universities for Research in Astronomy (AURA) under a cooperative agreement with the National Science Foundation. LBNL is managed by the Regents of the University of California under contract to the U.S. Department of Energy.

This project used data obtained with the Dark Energy Camera (DECam), which was constructed by the Dark Energy Survey (DES) collaboration. Funding for the DES Projects has been provided by the U.S. Department of Energy, the U.S. National Science Foundation, the Ministry of Science and Education of Spain, the Science and Technology Facilities Council of the United Kingdom, the Higher Education Funding Council for England, the National Center for Supercomputing Applications at the University of Illinois at Urbana-Champaign, the Kavli Institute of Cosmological Physics at the University of Chicago, Center for Cosmology and Astro-Particle Physics at the Ohio State University, the Mitchell Institute for Fundamental Physics and Astronomy at Texas A\&M University, Financiadora de Estudos e Projetos, Fundacao Carlos Chagas Filho de Amparo, Financiadora de Estudos e Projetos, Fundacao Carlos Chagas Filho de Amparo a Pesquisa do Estado do Rio de Janeiro, Conselho Nacional de Desenvolvimento Cientifico e Tecnologico and the Ministerio da Ciencia, Tecnologia e Inovacao, the Deutsche Forschungsgemeinschaft and the Collaborating Institutions in the Dark Energy Survey. The Collaborating Institutions are Argonne National Laboratory, the University of California at Santa Cruz, the University of Cambridge, Centro de Investigaciones Energeticas, Medioambientales y Tecnologicas-Madrid, the University of Chicago, University College London, the DES-Brazil Consortium, the University of Edinburgh, the Eidgenossische Technische Hochschule (ETH) Zurich, Fermi National Accelerator Laboratory, the University of Illinois at Urbana-Champaign, the Institut de Ciencies de l’Espai (IEEC/CSIC), the Institut de Fisica d’Altes Energies, Lawrence Berkeley National Laboratory, the Ludwig Maximilians Universitat Munchen and the associated Excellence Cluster Universe, the University of Michigan, NSF’s NOIRLab, the University of Nottingham, the Ohio State University, the University of Pennsylvania, the University of Portsmouth, SLAC National Accelerator Laboratory, Stanford University, the University of Sussex, and Texas A\&M University.

BASS is a key project of the Telescope Access Program (TAP), which has been funded by the National Astronomical Observatories of China, the Chinese Academy of Sciences (the Strategic Priority Research Program “The Emergence of Cosmological Structures” Grant \# XDB09000000), and the Special Fund for Astronomy from the Ministry of Finance. The BASS is also supported by the External Cooperation Program of Chinese Academy of Sciences (Grant \# 114A11KYSB20160057), and Chinese National Natural Science Foundation (Grant \# 12120101003, \# 11433005).

The Legacy Survey team makes use of data products from the Near-Earth Object Wide-field Infrared Survey Explorer (NEOWISE), which is a project of the Jet Propulsion Laboratory/California Institute of Technology. NEOWISE is funded by the National Aeronautics and Space Administration.

The Legacy Surveys imaging of the DESI footprint is supported by the Director, Office of Science, Office of High Energy Physics of the U.S. Department of Energy under Contract No. DE-AC02-05CH1123, by the National Energy Research Scientific Computing Center, a DOE Office of Science User Facility under the same contract; and by the U.S. National Science Foundation, Division of Astronomical Sciences under Contract No. AST-0950945 to NOAO.

%photoz
The Photometric Redshifts for the Legacy Surveys (PRLS) catalog used in this paper was produced thanks to funding from the U.S. Department of Energy Office of Science, Office of High Energy Physics via grant DE-SC0007914.
\end{acknowledgments}

\software{
    astropy \citep{astropy2013,astropy2018,astropy2022},
    emcee \citep{emcee2013},
    dynesty \citep{dynesty2004,dynesty2006,dynesty2009,dynesty_dynamic2019,dynesty2020,dynesty2024},
    HEALPix/healpy \citep{healpix2005,healpix2019}
    }   

\appendix
\section{Angular cross correlation and probability density}\label{sec:appendix_ang}
This Appendix presents the derivation of Equation~(\ref{eq:PDF_cross}),
which connects the angular cross-power spectrum of FRBs and galaxies with the DM PDF.
First, the FRB and galaxy overdensity fields
and their Fourier transforms are defined under the flat-sky approximation.
Next, the cross-power spectrum is evaluated via the Limber approximation.
Finally, we provide the explicit link between the cross-power spectrum and the DM PDF.

Under the flat-sky approximation, the comoving position is
$\vec{x}=(\chi\, \vec{\theta}, \chi)$,
where $\chi$ is the comoving distance and $\vec{\theta}$ is a two-dimensional angular displacement perpendicular to the line of sight.
The three-dimensional number densities are
\begin{eqnarray}
 n_{\rm Y}(\vec{x}) &=& \bar{n}_{\rm Y}(\chi)
 \left(1+\delta_{\rm Y}(\vec{\theta},\chi)\right),
\end{eqnarray}
for ${\rm Y} \in \{f,g\}$ ($f$ for FRBs and $g$ for galaxies),
where $\delta_{Y}(\vec{\theta},\chi)$ represents the density fluctuation at 
$\vec{x}=(\chi\vec{\theta}, \chi)$.
The observed two-dimensional distribution of FRBs on the celestial sphere 
is obtained by projecting the three-dimensional density along the line of sight,
weighted by the probability $p_f(\chi)$ that an FRB at distance $\chi$ is detected.
This is written as \citep{WanMas2025}
\begin{eqnarray}
 N_f(\vec{\theta}) &=& \int_0^\infty d\chi\, \chi^2 p_f(\chi) \bar{n}_{f}(\chi)\left(1+\delta_f(\vec{\theta},\chi)\right).
\end{eqnarray}
For a galaxy sample in a narrow bin centered at redshift $z_g$ corresponding to a
comoving distance $\chi_g$, we assume 
the radial selection function is approximated by $\Delta\chi_g\delta(\chi-\chi_g)$, 
where $\Delta \chi_g$ is the effective comoving width of the galaxy bin,
resulting in the observed two-dimensional galaxy distribution,
\begin{eqnarray}
 N_g(\vec{\theta}) =\chi_g^2\Delta\chi_g\,\bar{n}_{g}(\chi_g)\left(1+\delta_g(\vec{\theta},\chi_g)\right).
\end{eqnarray}

To analyze the clustering statistics, we define the two-dimensional overdensities as
\begin{eqnarray}
    \Delta N_Y(\vec{\theta}) &=& \frac{N_Y(\vec{\theta})-\bar{N}_{Y}}{\bar{N}_{Y}},
\end{eqnarray}
where $\bar{N}_{f} = \int_0^\infty d\chi\, \chi^2 p_f(\chi) \bar{n}_{f}(\chi)$ and 
$\bar{N}_{g} = \chi_g^2\Delta\chi_g\bar{n}_{g}(\chi_g)$
are the mean surface densities.
Under the flat-sky approximation, 
the two-dimensional Fourier component of the FRB overdensity 
can be evaluated by substituting the 
three-dimensional Fourier transform of the density fluctuations. 
The two-dimensional Fourier component $\Delta N_f(\vec{\ell})$, defined as 
$\Delta N_Y(\vec{\theta}) = \int d^2\ell\,e^{i\vec{\ell}\cdot\vec{\theta}}\Delta N_Y(\vec{\ell})/(2\pi)^2$,
is simplified to
\begin{eqnarray}
   \Delta N_f(\vec{\ell})
    =\frac{1}{\bar{N}_{f}}\int\frac{dk_z}{2\pi}\int d\chi\, 
    e^{ik_z\chi}p_f(\chi)\bar{n}_{f}(\chi)\delta_f(\vec{k}),
    \label{eq:2DNf_k}
\end{eqnarray}
where $\vec{k}= (k_x,k_y,k_z)= (\ell_x/\chi, \ell_y/\chi,k_z)$, 
$\vec{\ell} = (\ell_x,\ell_y)$, 
and $\delta_f(\vec{k})$ is the Fourier component of $\delta_f(\vec{x})$.
A similar evaluation for the galaxy overdensity yields
\begin{eqnarray}
    \Delta N_g(\vec{\ell})
     = \int\frac{dk_{z,g}}{2\pi}\frac{1}{\chi_g^2} e^{ik_{z,g}\chi_g}\delta_g(\vec{k}_g;\chi_g),
     \label{eq:2DNg_k}
\end{eqnarray}
where $\vec{k}_g= (\ell_x/\chi_g, \ell_y/\chi_g,k_{z,g})$ and
$\delta_g(\vec{k}_g;\chi_g)$ is the Fourier component 
of $\delta_g(\vec{x}_g)$ for $\vec{x}_g=(\chi_g\vec{\theta},\chi_g)$.

The angular cross-power spectrum of FRBs and galaxies is defined by
\begin{eqnarray}
\langle\Delta N_f(\vec{\ell})\Delta N_g^*(\vec{\ell}') \rangle 
= (2\pi)^2\delta(\vec{\ell}-\vec{\ell}')C_\ell^{\rm fg},
\end{eqnarray}
where $\langle\cdot\rangle$ represents the ensemble average.
By substituting Equations~(\ref{eq:2DNf_k}) and (\ref{eq:2DNg_k}), 
and introducing the linear bias assumption
$\delta_f(\vec{k})=b_{fg}(z)\delta_g(\vec{k})$,
where $b_{fg}(z)$ is the linear bias of FRBs relative to galaxies at redshift $z$, along with 
the definition of the galaxy auto-power spectrum
$\langle \delta_g(\vec{k})\delta_g^*(\vec{k}')\rangle
=(2\pi)^3\delta(\vec{k}-\vec{k}') P_{gg}(k;\chi_g)$,
we obtain the angular cross-power spectrum:
\begin{eqnarray}
 C_\ell^{\rm fg}&=&
   \frac{p_f(\chi_g)\bar{n}_{f}(\chi_g)}{\bar{N}_{f}}
   b_{fg}(z_g)
   P_{gg}(\vec{k};\chi_g|k_z=0),
   \label{eq:Clfg_all}
\end{eqnarray}
where we have used the Limber approximation 
$\int dk_z\,e^{ik_z(\chi-\chi_g)}P_{gg}(\vec{k})\simeq(2\pi)\delta(\chi-\chi_g)P_{gg}(\vec{k}|k_z=0)$
valid for $\ell\gg1$ when the FRB radial weight varies slowly over the radial correlation length, and $P_{gg}(\vec{k}|k_z=0)$ is the power spectrum with $k_z=0$.

We now extend this formalism to an FRB sample restricted 
within a specific DM bin, denoted as 
${\bf DM}_i = (\DM_i,\DM_{i+1}]$. 
In this case, the observing probability $p_f(\chi)$ 
is multiplied by $P_f({\bf DM}_i|\chi)$, the probability that a detected FRB at distance $\chi$ lies in ${\bf DM}_i$.
The corresponding angular cross-power spectrum is then modified as follows (see Equation~\ref{eq:Clfg_all})
\begin{eqnarray}
 C_\ell^{\rm fg}({\bf DM}_i)&=&
   \frac{
   %p_f(\chi_g|{\bf DM}_i)
   P_f({\bf DM}_i|\chi_g)p_f(\chi_g)
   \bar{n}_{f}(\chi_g)}{\bar{N}_{f}({\bf DM}_i)}
   b_{fg}(z_g)
   P_{gg}(\vec{k};\chi_g|k_z=0),
   \label{eq:Clfg_all_DM}
\end{eqnarray}
where
$\bar{N}_{f}({\bf DM}_i) =  \int_0^\infty d\chi\, \chi^2 P_f({\bf DM}_i|\chi)p_f(\chi) \bar{n}_{f}(\chi)$ is 
the mean surface density of observed FRBs in the $i$-th DM bin. 
For simplicity, we assume that the bias factor depends only on redshift and neglect any dependence on DM. 
This approximation may be reasonable if, at fixed redshift, the same host-galaxy population dominates across DM bins.
Therefore, at fixed $\ell$ and $z_g$, the probability of falling in a given DM bin is proportional to the product of the angular cross-power spectrum and the mean FRB surface density in that bin.
\begin{eqnarray}
    P_f({\bf DM}_i|\chi_g)
    &\propto& C_\ell^{\rm fg}({\bf DM}_i) \bar{N}_{f}({\bf DM}_i).
    \label{eq:PCNchi}
\end{eqnarray}

Finally, we relate these terms to the observable properties 
of an FRB survey. 
For a sufficiently narrow galaxy redshift bin ${\bm z}_j$,
Equation~(\ref{eq:PCNchi}) gives
\begin{eqnarray}
P_f({\bf DM}_i|{\bm z}_j)
&\propto& C_\ell^{\rm fg}({\bf DM}_i,{\bm z}_j) 
\bar{N}_{f}({\bf DM}_i).
\end{eqnarray}
Here, $P_f({\bf DM}_i|{\bm z}_j)$ is the integral of the conditional DM PDF over ${\bf DM}_i$.
This proportionality serves as the fundamental estimator for 
reconstructing the DM-redshift relation. By fitting
the DM dependence of this product to a theoretical model of $P_f({\bf DM}_i|{\bm z}_j)$, one can effectively constrain the 
cosmological parameters ${\bm \Theta}$.

%\section{Hubble constant estimates from ${r}$-band mock FRB simulations}\label{sec:appendix_sim}
\section{Hubble constants estimates under different assumptions and simulations}\label{sec:appendix_sim}
In this section, we present estimates of the Hubble constant 
under different assumptions for FRBs in the Second CHIME/FRB Catalog 
and for simulated mock FRBs.
Table~\ref{tab:rband} summarizes the estimated $h$ and corresponding assumptions.
For the Second CHIME/FRB Catalog, we conducted the MCMC analysis with the following changes:
(i) a uniform prior on the host DM in linear space (linear DM prior);
(ii) wider prior ranges than in the main text for all parameters except $h$, with $h\in[0.1,1.3]$, $\mu_{\rm host}\in[\ln 20,\ln800]$, $\sigma_{\rm host} \in[10^{-2},2.0]$, and $F \in[10^{-2},2.0]$ (wide prior);
(iii) finer DM bins with a width of $50\,{\rm pc\,cm^{-3}}$ (fine DM bin).
The estimates agree with the fiducial values in Table~\ref{tab:Hubble} within $1\sigma$ uncertainty. The width of these 1$\sigma$ intervals changes by up to 7\% for different priors and by up to 12\% for different DM binning.

We also present the estimated Hubble constant derived from mock FRB catalogs where the event rate is assumed proportional to $r$-band luminosity.
The simulation methodology follows that of Section~\ref{sec:simulation}, except that the $r$-band is used instead of the $g$-band.
We employ the luminosity function in \cite{MooCol2026}.
The estimated uncertainties are systematically higher than those from the $g$-band selected mock FRBs.
We note that for $f_{n_{\rm FRB}}=1$ cases, the peak of the PDF for $h$ is at the edge of the prior, and estimated values are significantly affected by the prior range of $h$.

%\nointerlineskip
\begin{deluxetable}{ccccc}
\tablewidth{\textwidth}
\tablecaption{
Estimates of $h$ for the CHIME FRBs under different assumptions (CHIME)
and for mock FRBs under the same assumptions in Section~\ref{sec:data} (Simulation ($r$)).
For the CHIME rows, the setup column indicates which assumption was changed
from that of Section~\ref{sec:data}.
\label{tab:rband}}
\tablehead{
\colhead{FRB data}&
\colhead{setup}&
\colhead{$f_{\rm n_{\rm FRB}}$} &
\colhead{$F$}&
\colhead{$h$}
}
\startdata
CHIME&
linear DM  prior & -- & free &  
$0.817^{+0.256}_{-0.176}$\\
CHIME&
linear DM  prior & -- & $10^{-0.75}$ &  
$0.964^{+0.185}_{-0.164}$\\
CHIME&
wide prior& -- & free  &  
$0.693^{+0.241}_{-0.144}$ \\
CHIME&
wide prior& -- & $10^{-0.75}$  &  
$0.887^{+0.201}_{-0.167}$ \\
CHIME&
fine DM bin & -- &free  &  
$0.839^{+0.252}_{-0.209}$ \\
CHIME&
fine DM bin & -- & $10^{-0.75}$  &  
$0.987^{+0.188}_{-0.203}$ \\
\tableline
Simulation ($r$) &
--& 1 & free  &  
$1.005^{+0.178}_{-0.254}$\\
Simulation ($r$)&
--&1 & $10^{-0.75}$ &  
$1.004^{+0.217}_{-0.212}$\\
Simulation ($r$) &
--& 10 & free  &  
$0.714^{+0.124}_{-0.104}$\\
Simulation ($r$)&
--&10 & $10^{-0.75}$ &  
$0.742^{+0.061}_{-0.053}$\\
Simulation ($r$) &
--& 30 &  free  & 
$0.718^{+0.106}_{-0.086}$ \\
Simulation ($r$) & 
--&30 & $10^{-0.75}$ &  
$0.777^{+0.047}_{-0.040}$ \\
\enddata
\end{deluxetable}
%\end{comment}

\bibliography{cite}{}
\bibliographystyle{aasjournalv7}

\end{document}